\documentclass[aps,prb,reprint,amsfonts,amsmath,amssymb,longbibliography,nofootinbib,floatfix,superscriptaddress]{revtex4-2}
\usepackage{graphicx}
\usepackage{capt-of}
\usepackage{mathtools}
\usepackage{newtxtext}
\usepackage[varg]{newtxmath}
\usepackage{bm}
\usepackage{mleftright}
\mleftright
\usepackage{hyperref}
\hypersetup{colorlinks=true,linkcolor=blue,citecolor=blue,urlcolor=blue}
\usepackage{orcidlink}
\DeclareMathOperator{\erfc}{erfc}
\DeclareMathOperator{\Tr}{Tr}

\begin{document}

\title[Photon-statistics control of a magnetic transition]{Photon-statistics control of a photoinduced magnetic phase transition}

\author{\mbox{Atsushi Ono\,\orcidlink{0000-0002-8813-4470}}}
\affiliation{\mbox{Department of Physics, Graduate School of Science, Tohoku University, Sendai 980-8578, Japan}}

\author{\mbox{Shohei Imai}}
\affiliation{\mbox{Department of Applied Physics, University of Tokyo, Hongo, Tokyo 113-0033, Japan}}
\date{\today}

\begin{abstract}
Photoinduced phase transitions have relied on coherent laser light with a well-defined electric-field waveform.
Bright squeezed vacuum (BSV), in contrast, is intense nonclassical light whose mean electric field vanishes at every instant.
Here, we show theoretically that BSV converts a double-exchange ferromagnet into a N\'eel antiferromagnet by driving itinerant electrons into a nonthermal distribution that reverses the effective spin interaction.
Since the collective switching threshold is sharp compared with the optical intensity distribution, most shots end in either the ferromagnetic or the N\'eel state, providing a macroscopic probe of shot-to-shot intensity fluctuations.
The broad intensity distribution of BSV enables switching below the coherent threshold.
At $90\%$ of the coherent threshold intensity in the long-coherence limit, displaced squeezed light with a squeezing fraction of just $2\%$ switches the magnet in about one-third of shots, whereas coherent light at the same mean intensity produces no switching.
Finite temporal coherence enhances switching well above threshold and yields an optimal coherence time near threshold, while the transition remains strongly sensitive to the temporal waveform even for pulses of comparable fluence.
Photon statistics and temporal coherence thus serve as control parameters for photoinduced phase transitions.
\end{abstract}

\maketitle
\setcounter{secnumdepth}{0}

Photoinduced phase transitions in condensed matter have been realized with intense coherent laser pulses, in which a well-defined classical electric field drives electrons and spins far from equilibrium \cite{Koshihara2022, Miyano1997, Okimoto2007, Matsubara2007, Rini2007}.
Quantum optics now supplies bright nonclassical states of light, such as bright squeezed vacuum (BSV), whose antisqueezed quadrature reaches intensities above $10^{12}\,\mathrm{W/cm}^2$ despite a vanishing mean electric field \cite{Rasputnyi2024}.
Such light modifies strong-field electronic processes including high-harmonic generation, multiphoton photoemission, and tunneling ionization \cite{Spasibko2017, Gorlach2023, EvenTzur2023, Stammer2023, Heimerl2024, Rasputnyi2024, Heimerl2025, Gothelf2025, Gonzalez2025, Jiang2026}.
In the weak-coupling multiphoton regime, a strong-field observable averages over the quadrature or intensity distribution of the light, and the unconditional state of matter is a classical mixture of states driven at definite field amplitudes \cite{Imai2026}.
A collective phase transition probes such light in a qualitatively different way.
When the switching threshold is narrow compared with the optical intensity distribution, most individual shots leave the material in one of two distinct macroscopic phases, so that the intensity fluctuations of the light, rather than its mean waveform, govern which phase is realized.
This raises the question of whether light with zero mean electric field can control macroscopic magnetic order in a correlated solid, and how photon statistics and temporal coherence act as optical control parameters.

Here, we demonstrate this light--matter interaction in the two-dimensional double-exchange model of a ferromagnetic metal, relevant to perovskite manganites.
Under coherent driving, a strong electric field induces a nearly uniform occupation of the lower Hund band and reverses the effective spin interaction from ferromagnetic to antiferromagnetic \cite{Ono2017, Ono2018, Inoue2022, Ono2023, Hamano2025}.
Representing intense nonclassical light by the prescribed-field ensemble carrying its intensity distribution, we compute the single-shot switching probability across squeezed, thermal, coherent, and displaced squeezed states of equal mean intensity.
BSV switches the magnet below the coherent threshold, displacing the squeezed vacuum tunes the switching probability continuously at fixed mean intensity, and finite coherence times reshape switching through an interplay of statistical narrowing and dynamical sensitivity.
Even under fast electronic thermalization and finite electron--lattice cooling, the photon-statistics-selected N\'eel state persists after a finite pulse before lattice cooling initiates recovery toward ferromagnetism.

\section{Results}

\subsection{Magnetic switching threshold}
\label{sec:cw}

We consider a two-dimensional double-exchange ferromagnet, in which the motion of itinerant electrons determines the effective interaction between localized spins.
Specifically, we simulate an $L\times L$ square lattice ($L=8$ unless noted, with closed-shell boundary conditions) at electron density $n_{\mathrm{e}}=1/2$ and Hund coupling $J_{\mathrm{H}}=4t_{\mathrm{h}}$, where $t_{\mathrm{h}}$ is the nearest-neighbor hopping.
Itinerant electrons and unit-length classical spins obey the one-body von Neumann equation and the Landau--Lifshitz--Gilbert equation at damping $\alpha=1$, respectively (Methods).
Throughout the model calculations, we set $\hbar=1$, $t_{\mathrm{h}}=1$, the lattice constant $a=1$, and the electron charge $e=1$.
The electrons are driven via a Peierls phase from a diagonally polarized field $\bm{A}(t)=[\eta(t)/\omega] [E_{\mathrm{s}}\sin\omega t+E_{\mathrm{c}}\cos\omega t ](1,1)$ at $\omega=1$, with smooth ramp $\eta(t)$, shot amplitude $A=\sqrt{E_{\mathrm{s}}^2+E_{\mathrm{c}}^2}$, and cycle-averaged intensity $I\propto A^2$.
Each trajectory starts from a slightly canted ferromagnet with the lowest single-particle states occupied.
Magnetic order is monitored through the spin structure factor $S(\bm{q})$ and the local antiferromagnetic weight $S_{\mathrm{AFM}}$ summed over a $\pm\pi/4$ window around $(\pi,\pi)$ (Methods).
The switching probability $P$ is the fraction of trajectories reaching $S_{\mathrm{AFM}}>1/2$ at the observation time $\tau_{\mathrm{obs}}$, the switching time $\tau_{\mathrm{sw}}$ is the first time at which $S(\bm{0})<1/2$, and the threshold $A_{\mathrm{c}}(\tau_{\mathrm{obs}})$ is the amplitude where $P$ crosses~$1/2$.

In the weak-coupling multiphoton limit, where the mean photon number is large and the coupling per photon is weak, the unconditional electronic state approaches a statistical mixture of states driven by classical fields \cite{Gorlach2023, EvenTzur2023, Gonzalez2025, Imai2026}.
For the Gaussian light states considered here, we sample these classical fields from the Wigner function of the light.
Compared with exact electron--photon evolution in an interacting chain, this prescribed-field ensemble converges to within a maximum occupation deviation of $7\times 10^{-4}$ at $4096$ photons (Methods and Extended Data Fig.~\ref{fig:ql}).
Each realization of a long-coherence quantum-light pulse therefore drives the magnet at a definite amplitude $A$, making the fixed-amplitude response $P_{\mathrm{cw}}(A,\tau_{\mathrm{obs}})$ the building block for any photon statistics.

\begin{figure*}[t]\centering
\includegraphics[width=\linewidth]{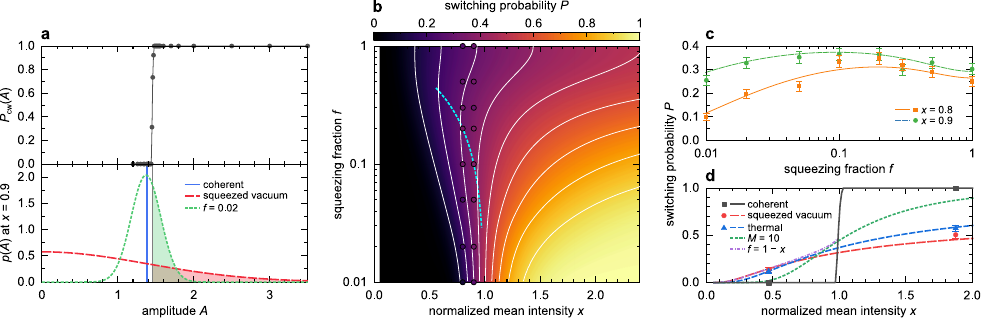}
\caption{Fixed-amplitude threshold and light-state control of switching at $\tau_{\mathrm{obs}}=300$, with $x=\langle I\rangle/I_{\mathrm{c}}(300)$.
\textbf{a},~Top: continuous-wave switching fraction $P_{\mathrm{cw}}(A)$.
Bottom: amplitude distributions at $x=0.9$ for coherent light (blue line), squeezed vacuum, and the displaced family Eq.~\eqref{eq:f} at $f=0.02$; the vertical gray line marks $A_{\mathrm{c}}(300)\approx 1.46$, and shaded tails give $P$ in the sharp-step limit.
\textbf{b},~Convolution map Eq.~\eqref{eq:conv} with contours every $0.1$ ($P=0.1$--$0.9$), near-threshold optimum $f^{\ast}=1-x$ (dashed), and real-time ensembles at $x=0.8$ and $0.9$ (circles).
\textbf{c},~Cuts at $x=0.8$ and $0.9$ comparing convolution (curves) with real-time counts (points).
\textbf{d},~Switching probability from Eq.~\eqref{eq:conv} (curves) and real-time ensembles at $A_0=1$ and $2$ (points) across the labeled light states.}
\label{fig:map}
\end{figure*}

Under fixed-amplitude continuous-wave driving, the ferromagnet converts into a N\'eel antiferromagnet, with switching slowing as $A$ approaches threshold from above \cite{Ono2017}.
Across initial canting realizations, $P_{\mathrm{cw}}(A)$ rises from zero to one over a narrow interval (Fig.~\ref{fig:map}a).
On $L=8$ at $\tau_{\mathrm{obs}}=300$, $A_{\mathrm{c}}(300)\approx 1.46$ with width $\Delta A\approx 0.04$--$0.06$.
This threshold stays at $A\approx 1.46$ for $L=8$--$24$, remains constant in vector-potential amplitude $A/\omega$ across $\omega=0.5$--$2$, and stays sharp at smaller damping, while the fixed-amplitude ferromagnetic decay time grows approximately logarithmically with inverse initial canting (Methods and Extended Data Figs.~\ref{fig:size} and \ref{fig:scale}).
Longer observation windows lower the dynamical threshold, to $A_{\mathrm{c}}(600)=1.40$ and to an intensity roughly $23\%$ below $I_{\mathrm{c}}(300)$ at $\tau_{\mathrm{obs}}=3600$.

Since the relative threshold width $\Delta I/I_{\mathrm{c}}$ is much smaller than the order-unity relative width of a squeezed or thermal intensity distribution, whether an individual shot switches is decided by whether its realized amplitude exceeds $A_{\mathrm{c}}$ (Fig.~\ref{fig:map}a).
At normalized mean intensity $x=\langle I\rangle/I_{\mathrm{c}}(300)=0.9$, a coherent drive lies strictly below $A_{\mathrm{c}}(300)$, whereas a squeezed vacuum places substantial weight above it.

\subsection{Photon-statistics control}
\label{sec:stat}

For a pulse whose amplitude remains constant over $\tau_{\mathrm{obs}}$, the switching probability is the convolution of $P_{\mathrm{cw}}(A,\tau_{\mathrm{obs}})$ with the optical amplitude distribution $p(A)$,
\begin{gather}
P=\int_{0}^{\infty}p(A)\,P_{\mathrm{cw}}(A,\tau_{\mathrm{obs}})\,\mathrm{d}A.
\label{eq:conv}
\end{gather}
When $P_{\mathrm{cw}}(A,\tau_{\mathrm{obs}})$ behaves as a sharp step at $A_{\mathrm{c}}(\tau_{\mathrm{obs}})$, Eq.~\eqref{eq:conv} reduces to the intensity tail,
\begin{gather}
P\approx\mathrm{Prob}\bigl(I>I_{\mathrm{c}}(\tau_{\mathrm{obs}})\bigr).
\label{eq:avg}
\end{gather}
For a single-mode squeezed vacuum ($E_{\mathrm{s}}=A_0 z$ and $E_{\mathrm{c}}=0$, with standard normal $z$; chi-squared intensity distribution, $\langle I\rangle\propto A_0^2$) and for thermal light (exponential intensity distribution; Methods), Eq.~\eqref{eq:avg} yields
\begin{gather}
P_{\mathrm{SV}}=\erfc\sqrt{\frac{1}{2x}},
\quad
P_{\mathrm{th}}=\mathrm{e}^{-1/x},
\label{eq:P}
\end{gather}
respectively, where $x=\langle I\rangle/I_{\mathrm{c}}(\tau_{\mathrm{obs}})$ is the normalized mean intensity.
A coherent drive is a step at $x=1$.

BSV therefore switches the magnet below the coherent threshold (Fig.~\ref{fig:map}d).
In the sharp-step limit, a coherent pulse of mean intensity $x<1$ leaves the ferromagnet intact, whereas the pronounced high-intensity tail of BSV switches a finite fraction of shots.
Since the Gaussian distribution of its antisqueezed quadrature retains weight near zero at any finite $x$, $P_{\mathrm{SV}}$ rises steeply well below threshold yet approaches unity slowly above threshold.
The relative switching probability among light states follows the weight of $p(I)$ above $I_{\mathrm{c}}$, so single-mode BSV yields a higher $P$ than thermal light for $x<0.65$, whereas thermal light exceeds it above that crossing.
Narrowing the distribution suppresses subthreshold switching strongly; in the sharp-step limit at $x=0.3$, increasing the squeezed-vacuum mode number from one to $M=10$ (Gamma intensity distribution; Methods) lowers $P$ by more than two orders of magnitude.
Real-time ensembles for squeezed, thermal, and coherent drives at $A_0=1$ and $2$ ($x\lesssim 2$) follow both Eq.~\eqref{eq:conv} and Eq.~\eqref{eq:P} within binomial errors (Fig.~\ref{fig:map}d).

Displacing the squeezed vacuum along the antisqueezed quadrature produces a phase-squeezed state and turns photon statistics into a continuous control parameter at fixed mean intensity; in the bright, strongly squeezed limit,
\begin{gather}
E_{\mathrm{s}}=\sqrt{1-f}\,A_0+\sqrt{f}\,A_0 z,\quad E_{\mathrm{c}}=0,
\label{eq:f}
\end{gather}
which interpolates from a coherent state ($f=0$) to a squeezed vacuum ($f=1$) as a single displaced mode rather than an incoherent mixture.
The displacement $\beta$ and the squeezing parameter $r$ determine the squeezing fraction,
\begin{gather}
f=\frac{\sinh^2 r}{\lvert\beta\rvert^2+\sinh^2 r},
\label{eq:frac}
\end{gather}
the fraction of photons in the squeezed field, which can remain small even at large $r$.
A related interpolation at fixed mean photon number has recently been studied in strong-field ionization \cite{Liu2026}.
Evaluating Eq.~\eqref{eq:conv} with the measured $P_{\mathrm{cw}}$ maps $P(x,f)$ across the family (Fig.~\ref{fig:map}b).
Just below threshold, a small squeezing fraction suffices.
At $x=0.9$, a coherent pulse switches none, whereas $f=0.02$ switches $0.33$ of shots.
Real-time ensembles at $x=0.8$ and $0.9$ agree with Eq.~\eqref{eq:conv} with no adjustable parameter (Fig.~\ref{fig:map}c), with $P$ peaking at $f=0.2$ for $x=0.8$, above the squeezed-vacuum value.

Since $E_{\mathrm{c}}=0$ in Eq.~\eqref{eq:f}, the shot amplitude is $A=\lvert E_{\mathrm{s}}\rvert$, and a sharp threshold is crossed by either tail, $E_{\mathrm{s}}>A_{\mathrm{c}}$ or $E_{\mathrm{s}}<-A_{\mathrm{c}}$.
At fixed $x$, increasing $f$ shifts the mean $\sqrt{1-f}\,A_0$ toward zero and broadens the distribution.
Just below threshold, the negative tail contributes negligibly near the optimum; maximizing the positive-tail probability yields $f^{\ast}\approx 1-x$, giving
\begin{gather}
P_{\max}=\frac{1}{2}\erfc\sqrt{\frac{1-x}{2x}}.
\label{eq:Pmax}
\end{gather}
At $x=0.9$, $P_{\max}\approx 0.37$ at $f^{\ast}=0.1$, so $f=0.02$ ($P=0.33$) already captures most of this maximum.
Well below threshold, the negative tail also contributes; in the sharp-step limit, the optimum reaches $f^{\ast}=1$ for $x\le 1/3$, and single-mode BSV stays essentially optimal up to $x\approx 0.4$.

Crucially, the normalized second intensity moment $g^{(2)}=\langle I^2\rangle/\langle I\rangle^2$ alone does not determine $P$.
For Eq.~\eqref{eq:f}, $g^{(2)}=1+4f-2f^2$.
At $f=1-1/\sqrt{2}$, displaced squeezed light and thermal light both have $g^{(2)}=2$, yet Eq.~\eqref{eq:conv} gives switching probabilities of $0.349$ and $0.332$, respectively, at $x=0.9$, and their ordering reverses below $x\approx 0.33$.

\subsection{Single-shot magnetic ordering}
\label{sec:shots}

\begin{figure*}[t]\centering
\includegraphics[width=\linewidth]{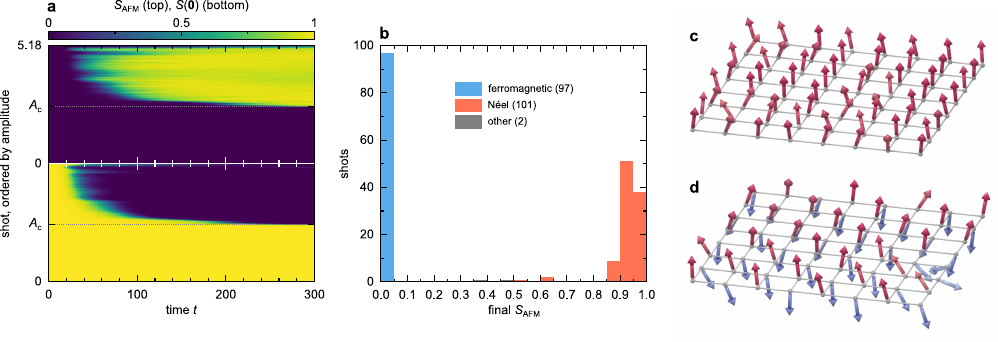}
\caption{Single-shot order formation in the squeezed-vacuum ensemble at $A_0=2$ ($x\approx 1.88$; $200$ trajectories at $\tau_{\mathrm{obs}}=300$).
\textbf{a},~$S_{\mathrm{AFM}}$ (top) and $S(\bm{0})$ (bottom), ordered by realized amplitude; dotted lines mark $A_{\mathrm{c}}(300)\approx 1.46$.
\textbf{b},~Final $S_{\mathrm{AFM}}$ distribution divided into ferromagnetic ($S(\bm{0})>1/2$), N\'eel ($S_{\mathrm{AFM}}>1/2$), and intermediate shots.
\textbf{c},\textbf{d},~Spin configurations of the largest-amplitude ferromagnetic shot ($A=1.44$, \textbf{c}) and the lowest-amplitude shot with $S_{\mathrm{AFM}}>0.9$ ($A=1.51$, \textbf{d}).
Arrow color encodes $S_i^z$ (red, $+1$; gray, $0$; blue, $-1$).}
\label{fig:shots}
\end{figure*}

Since each shot evolves at its realized amplitude, the ensemble bifurcates into distinct macroscopic orders across $A_{\mathrm{c}}(300)$ (Fig.~\ref{fig:shots}).
In the BSV ensemble at $A_0=2$ ($x\approx 1.88$), Eq.~\eqref{eq:P} gives $P_{\mathrm{SV}}\approx 0.47$, so shots lie on both sides of the threshold.
Of the $200$ trajectories, all $97$ shots below threshold remain ferromagnetic and $101$ of the $103$ shots above threshold form a N\'eel state, so $198$ of $200$ shots ($99\%$) follow the threshold prediction (Fig.~\ref{fig:shots}b--d).
Only two strong-field shots near $A\approx 4.8$ lose ferromagnetic order without reaching $S_{\mathrm{AFM}}>1/2$ by $\tau_{\mathrm{obs}}$, owing to strong interband excitation.

Although $\tau_{\mathrm{sw}}$ lengthens near threshold, $S_{\mathrm{AFM}}$ grows rapidly once switching begins, so by $\tau_{\mathrm{obs}}$ most shots have either completed the transition or not yet started it.
Together with an optical amplitude distribution much wider than $\Delta A$, this produces a strongly bimodal distribution of ferromagnetic and N\'eel shots.
At a fixed amplitude right at threshold, by contrast, many trajectories remain mid-transition, with most shots on $L=16$ at $A=1.46$ still in $0.2<S_{\mathrm{AFM}}<0.8$ at $t=300$.

\subsection{Temporal-coherence control}
\label{sec:coh}

\begin{figure*}[t]\centering
\includegraphics[width=\linewidth]{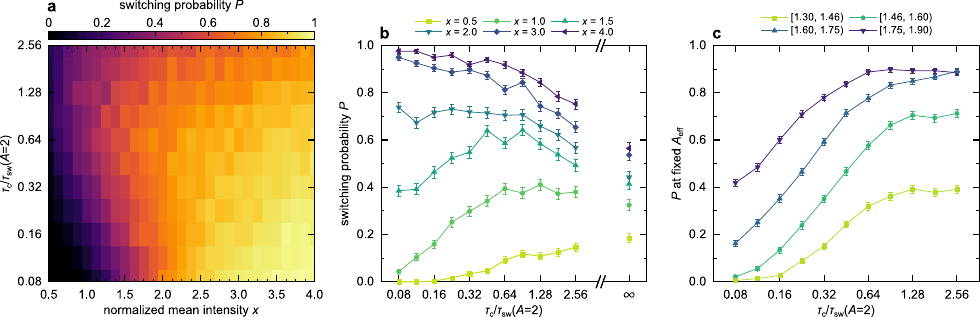}
\caption{Switching probability for a fluctuating drive at $\tau_{\mathrm{obs}}=300$, with coherence time in units of $\tau_{\mathrm{sw}}(A{=}2)=62.5$.
\textbf{a},~Map for the Gaussian-correlated envelope Eq.~\eqref{eq:ou}.
\textbf{b},~Cuts through \textbf{a} at six mean intensities; points at $\infty$ show the frozen single-mode squeezed vacuum.
\textbf{c},~Conditional switching probability in four intervals of the effective envelope amplitude $A_{\mathrm{eff}}$ [Eq.~\eqref{eq:Aeff}], combined across all mean intensities.}
\label{fig:coh}
\end{figure*}

Equation~\eqref{eq:conv} assumes a coherence time $\tau_{\mathrm{c}}$ longer than $\tau_{\mathrm{obs}}$.
The temporal coherence of laser light has long been known to affect multiphoton ionization \cite{Lecompte1975}, and single-shot measurements of femtosecond BSV reveal substantial variations in temporal and spectral profiles \cite{Kern2026}; in a finite-bandwidth beam, the field amplitude fluctuates within each pulse on the timescale $\tau_{\mathrm{c}}$.
To isolate this effect, we model the drive with a carrier-modulated fluctuating envelope,
\begin{gather}
\bm{A}(t)=\frac{\eta(t)}{\omega}\,X(t)\sin(\omega t+\phi)\,(1,1),
\label{eq:ou}
\end{gather}
where $\phi$ is uniform on $[0,2\pi)$ and $X(t)$ is a zero-mean stationary Gaussian process with $\langle X(t)X(t')\rangle=A_0^2\exp[-\pi(t-t')^2/(4\tau_{\mathrm{c}}^2)]$, integral correlation time $\tau_{\mathrm{c}}$, Gaussian vector-potential spectral half width $\Delta\omega/\omega\approx 1.48/(\omega\tau_{\mathrm{c}})$, and finite envelope-derivative variance $\langle\dot{X}^2\rangle=\pi A_0^2/(2\tau_{\mathrm{c}}^2)$.
Equation~\eqref{eq:ou} retains the antisqueezed quadrature and recovers the frozen single-mode BSV limit as $\tau_{\mathrm{c}}\to\infty$ with uniformly sampled $\phi$.

When $X(t)$ varies within $\tau_{\mathrm{obs}}$, temporal coherence reshapes the switching probability into three distinct regimes (Fig.~\ref{fig:coh}a,b).
Below threshold ($x=0.5$), shortening $\tau_{\mathrm{c}}$ suppresses switching, with no switching observed at the shortest coherence times.
Well above threshold ($x\ge 2$), finite $\tau_{\mathrm{c}}$ instead enhances switching substantially above the frozen-BSV limit, driving $P$ close to unity at $x=3$ and $4$.
Near threshold ($x=1$ and $1.5$), $P(\tau_{\mathrm{c}})$ is nonmonotonic, peaking near $\tau_{\mathrm{c}}\sim\tau_{\mathrm{sw}}$ before decreasing at shorter $\tau_{\mathrm{c}}$.
Filtered Ornstein--Uhlenbeck envelopes reproduce both subthreshold suppression and above-threshold enhancement (Methods).

For $\tau_{\mathrm{c}}\gtrsim\tau_{\mathrm{sw}}$, these trends are governed by the longest continuous dwell interval $t_{>}$ with $\lvert X(t)\rvert>A_{\mathrm{c}}$ (Methods and Extended Data Fig.~\ref{fig:ou}).
Above threshold, temporal fluctuations give each pulse multiple chances to dwell above $A_{\mathrm{c}}$ longer than $\tau_{\mathrm{sw}}$, whereas below threshold they cut short rare excursions before switching completes.
Across the full range of $\tau_{\mathrm{c}}$, the behavior reflects two competing channels: narrowing of the shot-to-shot distribution of time-integrated envelope intensity, and dynamical sensitivity to the temporal waveform.
We quantify the time-integrated envelope drive of each shot by
\begin{gather}
A_{\mathrm{eff}}=\left[\frac{\int_{0}^{\tau_{\mathrm{obs}}}\eta(t)^2 X(t)^2\,\mathrm{d}t}{\int_{0}^{\tau_{\mathrm{obs}}}\eta(t)^2\,\mathrm{d}t}\right]^{1/2}.
\label{eq:Aeff}
\end{gather}
As $\tau_{\mathrm{c}}$ falls below $\tau_{\mathrm{obs}}$, each pulse averages over many independent fluctuations, narrowing the distribution of $A_{\mathrm{eff}}$ around $A_0=\sqrt{x}\,A_{\mathrm{c}}$; by itself, this statistical narrowing drives the weight above $A_{\mathrm{c}}$ toward zero for $x<1$ and upward for $x\ge 1$.
Within each fixed interval of $A_{\mathrm{eff}}$, however, shortening $\tau_{\mathrm{c}}$ sharply suppresses switching and raises the effective amplitude required to switch (Fig.~\ref{fig:coh}c).
In $A_{\mathrm{eff}}\in[1.60,1.75)$, for example, $P$ drops from $0.89$ at $\tau_{\mathrm{c}}=160$ to $0.16$ at $\tau_{\mathrm{c}}=5$, and including the envelope-derivative contribution in the effective electric-field intensity makes this suppression even sharper (Methods).
Consequently, the static estimate $\langle P_{\mathrm{cw}}(A_{\mathrm{eff}})\rangle$ strongly overestimates switching at short $\tau_{\mathrm{c}}$.
At $x=1.5$ and $\tau_{\mathrm{c}}=5$, statistical narrowing lifts the static prediction from the frozen value $0.41$ to $0.95$, whereas dynamical sensitivity reduces the realized probability back to $0.38$, producing the near-threshold peak in Fig.~\ref{fig:coh}b.
Temporal coherence thus serves as a second independent control parameter governed by $\tau_{\mathrm{c}}/\tau_{\mathrm{sw}}$.

\subsection{Nonthermal ordering and post-pulse control}
\label{sec:nonthermal}

\begin{figure*}[t]\centering
\includegraphics[scale=1]{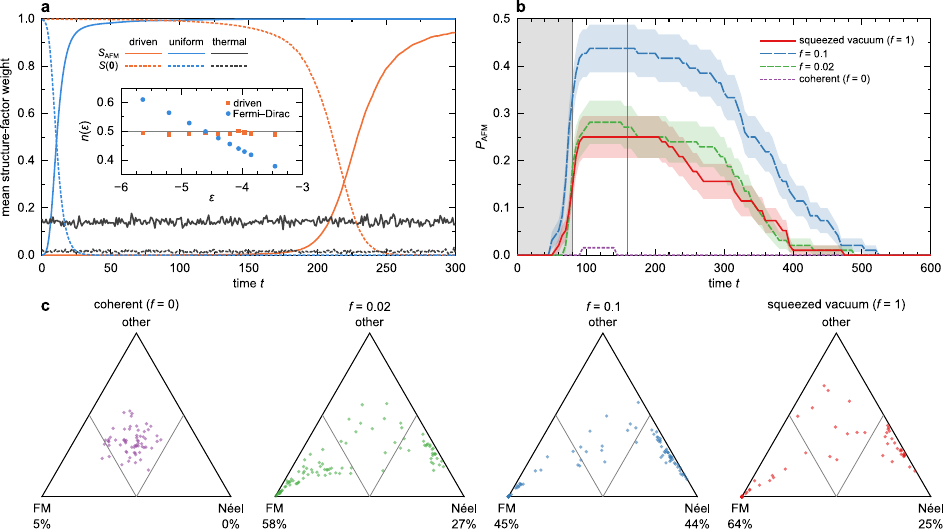}
\caption{Nonthermal origin and photon-statistics control of transient post-pulse magnetic order.
\textbf{a},~Mean $S_{\mathrm{AFM}}$ (solid) and $S(\bm{0})$ (dashed) for continuous-wave driving ($A=1.5$), a uniform lower-band occupation without light, and thermal equilibrium ($T=2.3$).
Inset: lower-band instantaneous-eigenbasis occupation $n(\varepsilon)$ under driving and for a Fermi--Dirac distribution at $T=2.3$ on the same spin backgrounds (horizontal line, $n=1/2$).
\textbf{b},~Switching probability $P_{\mathrm{AFM}}(t)$ (curves) and binomial standard error (shaded bands) for finite pulses ($A_0=1.556$, $\tau_{\mathrm{on}}=60$, $\tau_{\mathrm{rel}}=32$, $\tau_{\mathrm{bath}}=1187$; $n=64$ for $f=0$, $n=96$ otherwise); gray shading marks illumination ($t\le 80$) and vertical lines mark $t=80$ and $160$.
\textbf{c},~Single-shot ternary distributions of $\bigl(S(\bm{0}),\,S_{\mathrm{AFM}},\,1-S(\bm{0})-S_{\mathrm{AFM}}\bigr)$ at $t=160$ for the ensembles in \textbf{b}; interior lines mark $S(\bm{0})=1/2$ and $S_{\mathrm{AFM}}=1/2$, with ferromagnetic (FM) and N\'eel fractions shown at the bottom corners.}
\label{fig:nonthermal}
\end{figure*}

The photoinduced N\'eel state arises from uniform occupation of the lower Hund band.
Preparing the lower band with a uniform occupation of one half and the upper band empty, with no light and no Langevin noise, drives the same ferromagnet to $S_{\mathrm{AFM}}>1/2$ within tens of time units (Fig.~\ref{fig:nonthermal}a).
Whereas a cold, half-filled lower band gains kinetic energy by aligning spins, uniform occupation removes this first-order gain and leaves virtual hopping of order $t_{\mathrm{h}}^2/J_{\mathrm{H}}$, which favors N\'eel order \cite{Ono2017, Ono2018}.
Continuous-wave driving at $A=1.5$ maintains this uniform distribution, $n(\varepsilon)\approx 1/2$ across the lower band, where $n(\varepsilon)$ is the occupation of instantaneous eigenstates at single-particle energy $\varepsilon$, with fewer than $0.01$ electrons per site in the upper band (Fig.~\ref{fig:nonthermal}a, inset).
A Fermi--Dirac distribution at temperature $T=2.3$ on the same spin backgrounds instead decreases substantially across the lower band.
In contrast, full electron--spin equilibrium at $T=2.3$ (matching the electronic energy stored at $A=1.5$, $t=300$) or at $T=6.1$ (matching total drive work including Gilbert dissipation) is paramagnetic, with $S(\bm{q})\approx 1/N$ and zero trajectories reaching $S_{\mathrm{AFM}}>1/2$, compared with $\langle S_{\mathrm{AFM}}\rangle=0.94$ under driving (Fig.~\ref{fig:nonthermal}a; Methods).

Electronic scattering and lattice cooling govern how this nonthermal order evolves after a finite pulse.
We include two relaxation channels in the one-body electronic density matrix (Methods): energy-conserving thermalization toward an instantaneous Fermi--Dirac distribution at effective temperature $T_{\mathrm{eff}}$ with $\tau_{\mathrm{rel}}=32$ ($\approx 70\,\mathrm{fs}$ for $t_{\mathrm{h}}=0.3\,\mathrm{eV}$), and electron--lattice cooling toward a cold bath ($T_{\mathrm{bath}}=0.05$) with $\tau_{\mathrm{bath}}=1187$ ($\approx 2.6\,\mathrm{ps}$), motivated by the $78\,\mathrm{fs}$ carrier thermalization and $2.6\,\mathrm{ps}$ electron--lattice cooling times in $\mathrm{La}_{0.7}\mathrm{Ca}_{0.3}\mathrm{MnO}_3$ \cite{Bielecki2010}.
Since the N\'eel lower band is only a few $t_{\mathrm{h}}$ wide, hot thermalized electrons retain a nearly uniform occupation while they hold their energy, whereas a ferromagnet at the same electronic temperature without light stays ferromagnetic (Methods).
Figure~\ref{fig:nonthermal}b shows four finite-pulse ensembles ($\tau_{\mathrm{on}}=60$, drive off at $t=80$, fixed $\alpha=1$) at the same mean intensity ($A_0=\sqrt{\langle A^2\rangle}=1.556$) with both channels active throughout, just below the finite-pulse threshold $A_{\mathrm{c}}^{\mathrm{pulse}}(160)\approx 1.63$ ($x_{\mathrm{eff}}\approx 0.91$; Methods).
During illumination, photon statistics sets the fraction of strongly excited shots, with no coherent trajectories switching while squeezed ensembles already reach $P_{\mathrm{AFM}}(80)=0.15$--$0.33$.
After turn-off, hot electrons sustain and further develop the order.
All $64$ shots that have switched by $t=80$ remain in the N\'eel state through $t=200$, joined by $28$ delayed post-pulse crossings by the readout time $t=160$ ($0.18\,\mathrm{ps}$, or $2.5\,\tau_{\mathrm{rel}}$, after pulse end).
At $t=160$, $P_{\mathrm{AFM}}$ vanishes for coherent light yet reaches $0.44$ at $f=0.1$ and $0.25$--$0.27$ for $f=0.02$ and squeezed vacuum (consistent with single-mode intensity convolution; Methods).
As electron--lattice cooling subsequently lowers $T_{\mathrm{eff}}$, ferromagnetic order begins to recover and the N\'eel fraction vanishes in all four ensembles by $t=600$ ($1.1\,\mathrm{ps}$ after pulse end; Methods).
Without lattice cooling ($\tau_{\mathrm{bath}}\to\infty$), threshold-proximate coherent shots instead drift slowly upward after the pulse, showing that delayed switching near threshold is sensitive to electronic cooling (Methods).

At the post-pulse readout time $t=160$, the shot-to-shot contrast appears directly in the ternary distribution of ferromagnetic, N\'eel, and remaining spectral weights (Fig.~\ref{fig:nonthermal}c).
Coherent shots cluster near the center of the simplex, with $95\%$ satisfying neither ordering criterion, whereas introducing a squeezing fraction of only $0.02$ redistributes shots toward the ferromagnetic and N\'eel corners.
Thus, photon statistics controls both the probability of N\'eel ordering and the distribution of magnetic outcomes at fixed mean intensity, and the resulting contrast persists beyond the optical pulse even under electronic thermalization and lattice cooling (robustness to the classification cut is verified in Methods).

\section{Discussion}

The sharp collective threshold distinguishes magnetic switching from previously studied nonlinear responses to BSV \cite{Spasibko2017, Gorlach2023, Heimerl2024, Rasputnyi2024, Heimerl2025, Jiang2026}.
Whereas an $n$th-order perturbative nonlinear yield probes the $n$th moment of $p(I)$ \cite{Spasibko2017}, a sharp transition directly reflects the integrated tail probability above $I_{\mathrm{c}}$ shot by shot.
Accordingly, among the Gaussian light states studied here, the optimal state depends on mean intensity.
Single-mode BSV, with its pronounced high-intensity tail, switches most efficiently well below threshold, displaced squeezed light peaks just below threshold, and coherent light dominates on the saturated plateau above threshold.
Conversely, for any intensity distribution of fixed shape with $u=I/\langle I\rangle$ and density $q(u)$, scanning the mean intensity reconstructs $q(u)$ directly from $P(x)=\int_{1/x}^{\infty}q(u)\,\mathrm{d}u$:
\begin{gather}
q(1/x)=x^{2}\frac{\mathrm{d}P}{\mathrm{d}x},
\label{eq:qrec}
\end{gather}
with smoothing set by the finite step width $\Delta I/I\approx 6\%$ and statistical uncertainty governed by the shot count.

For representative manganite scales ($t_{\mathrm{h}}=0.3\,\mathrm{eV}$, $a=0.4\,\mathrm{nm}$), the $\tau_{\mathrm{obs}}=300$ ($0.66\,\mathrm{ps}$) threshold corresponds to a vacuum-equivalent internal intensity of $\approx 3.2\times 10^{11}\,\mathrm{W/cm}^{2}$ near $\lambda\approx 4.1\,\upmu\mathrm{m}$ (Methods), well below the $2\,\mathrm{TW/cm}^{2}$ demonstrated for single-mode BSV in $25\,\mathrm{fs}$ near-infrared pulses \cite{Rasputnyi2024}.
Experimental realization therefore requires mid-infrared bright squeezed sources with pulse durations exceeding $\tau_{\mathrm{sw}}$, films much thinner than the linear absorption length for uniform internal intensity, and a low-loss spectral window since linear absorption is not required for switching (Methods).
At $\alpha=0.2$, the switching threshold remains sharp for $\tau_{\mathrm{obs}}=600$ (Extended Data Fig.~\ref{fig:scale}b and Methods); this damping is still substantially larger than near-equilibrium values $\alpha\sim 10^{-3}$--$10^{-2}$ from ferromagnetic resonance in clean metallic manganites \cite{Haspot2022}.

Our framework yields a direct experimental test.
For sufficiently long coherence times ($\tau_{\mathrm{c}}\gtrsim\tau_{\mathrm{obs}}$), uniform internal intensity, and negligible carrier-phase sensitivity (or matched phase distributions), Eq.~\eqref{eq:conv} predicts switching under squeezed or thermal light without adjustable parameters from the measured coherent response $P_{\mathrm{cw}}(A)$ and the independently characterized optical intensity distribution; in the sharp-threshold limit, Eq.~\eqref{eq:conv} reduces to Eq.~\eqref{eq:P} for single-mode BSV and thermal light.
Deviations at long $\tau_{\mathrm{c}}$ would signal physics beyond an intensity-tail response, and N\'eel order with a cold lower band would point beyond uniform occupation.
Since Eq.~\eqref{eq:conv} relies only on prescribed-field sampling, it generalizes to other photoinduced phase transitions with sharp thresholds, where switching again follows Eq.~\eqref{eq:avg}.

Cavity quantum materials \cite{GarciaVidal2021, Schlawin2022, Bloch2022, Lu2025} offer complementary routes to controlling exchange interactions, competing electronic orders, and magnetic phases through quantum Floquet engineering and cavity vacuum fluctuations \cite{Sentef2020, Li2020, VinasBostrom2023}.
A classical mixture of field amplitudes may no longer suffice for low-photon-number non-Gaussian states \cite{Imai2026pra}, at finite light--matter coupling \cite{Ono2026}, or under projective conditioning on the light field \cite{Imai2026pra2, Imai2026}, allowing optical quantum coherence and light--matter entanglement to enter collective ordering directly.
The sharp collective threshold converts optical intensity fluctuations into distinct macroscopic magnetic outcomes.
Squeezing fraction and temporal coherence thus provide two optical control parameters for photoinduced phase transitions at fixed mean intensity.

%\clearpage
\section{Methods}

\subsection{Model and numerical integration}
\label{sec:meth_model}

The double-exchange (ferromagnetic Kondo lattice) Hamiltonian on an $L\times L$ square lattice with unit-length classical spins $\bm{S}_i$ is
\begin{align}
H&=-t_{\mathrm{h}}\sum_{\langle ij\rangle s}
\Bigl(\mathrm{e}^{-\mathrm{i}\bm{A}\cdot(\bm{r}_i-\bm{r}_j)}
c_{is}^{\dagger}c_{js}+\mathrm{H.c.}\Bigr)\notag\\
&\quad -J_{\mathrm{H}}\sum_{iss'} \bm{S}_i\cdot c_{is}^{\dagger}\bm{\sigma}_{ss'} c_{is'},
\label{eq:H}
\end{align}
where $c_{is}^{\dagger}$ creates an electron of spin $s$ at site $i$, $\bm{\sigma}$ is the vector of Pauli matrices, $\bm{r}_i$ is the site position, and $\bm{A}$ is the vector potential.
We set the electron density $n_{\mathrm{e}}=1/2$ (half filling of the lower Hund band), $J_{\mathrm{H}}=4t_{\mathrm{h}}$, and units $t_{\mathrm{h}}=\hbar=a=e=1$.
Since the Hamiltonian is quadratic in the electron operators for any fixed spin configuration and vector potential, the one-body density matrix $\rho_{\alpha\beta}=\langle c_{\beta}^{\dagger}c_{\alpha}\rangle$ obeys the von Neumann equation
\begin{gather}
\frac{\mathrm{d}\rho}{\mathrm{d}t}=-\mathrm{i}\bigl[H(t),\rho\bigr],
\label{eq:vN}
\end{gather}
where $H(t)$ denotes the corresponding single-particle Hamiltonian matrix [as also in Eqs.~\eqref{eq:rho} and \eqref{eq:W}].
For the pure initial states used in the coherent dynamics, this evolution is equivalent to the time-dependent Schr\"odinger equation for the occupied orbitals.
The spins obey the Landau--Lifshitz--Gilbert equation,
\begin{gather}
\frac{\mathrm{d}\bm{S}_i}{\mathrm{d}t}
=\bm{S}_i\times\bm{h}_i
-\alpha\bm{S}_i\times\frac{\mathrm{d}\bm{S}_i}{\mathrm{d}t},
\quad
\bm{h}_i=J_{\mathrm{H}}\langle\bm{\sigma}_i\rangle,
\label{eq:LLG}
\end{gather}
with $\langle\bm{\sigma}_i\rangle=\Tr(\bm{\sigma}_i\rho)$, where $\bm{\sigma}_i$ is the single-particle spin operator at site $i$, and damping $\alpha=1$ unless noted.
Undamped Hund dynamics conserves total spin $\bm{S}_{\mathrm{tot}}=\sum_i(\bm{S}_i+\langle\bm{\sigma}_i\rangle/2)$, so Gilbert damping governs the magnetization rate \cite{Ono2017}; we examine damping down to $\alpha=0.05$.
The noiseless Gilbert term acts as a zero-temperature spin bath.

Boundaries are periodic along $x$ and antiperiodic along $y$, the unique periodic/antiperiodic choice yielding a closed-shell ferromagnetic metal at half filling for even $L=8$--$24$ \cite{Ono2017}.
Each trajectory begins from a ferromagnet canted by polar angles uniform on $[0,\delta\theta]$ ($\delta\theta=0.1\,\mathrm{rad}$ unless noted) and random azimuths, with the lowest $N_{\mathrm{e}}=n_{\mathrm{e}}L^2$ single-particle orbitals occupied.
For unitary electronic evolution, electrons and spins are integrated jointly by fourth-order Runge--Kutta ($\Delta t=0.01$) with reorthonormalization of the occupied orbitals and no reprojection onto instantaneous eigenstates; when electronic relaxation is included, the full one-body density matrix $\rho$ is evolved directly via Eq.~\eqref{eq:rho}.
A diagonally polarized monochromatic drive has vector potential
\begin{gather}
\bm{A}(t)=\frac{\eta(t)}{\omega}
\bigl[E_{\mathrm{s}}\sin\omega t+E_{\mathrm{c}}\cos\omega t\bigr](1,1),
\label{eq:A}
\end{gather}
where $\eta(t)$ rises as $\sin^2$ over duration $10$ to unity (and in pulse runs stays at unity for $\tau_{\mathrm{on}}$ before falling identically), $\omega=1$ unless noted, peak electric field $\lvert\bm{E}\rvert=\sqrt{2}\,A$ with $A=\sqrt{E_{\mathrm{s}}^2+E_{\mathrm{c}}^2}$, and vacuum-equivalent intensity $I=\frac{1}{2}c\epsilon_0\lvert\bm{E}\rvert^2$ (corresponding to an in-medium energy flux $n_{\mathrm{r}}I$ for refractive index $n_{\mathrm{r}}$).

The spin structure factor and local antiferromagnetic weight are
\begin{gather}
S(\bm{q})=\frac{1}{N^2}
\Bigl\lvert\sum_i\bm{S}_i\,
\mathrm{e}^{\mathrm{i}\bm{q}\cdot\bm{r}_i}\Bigr\rvert^2,
\quad N=L^2,
\label{eq:Sq}
\end{gather}
normalized to $\sum_{\bm{q}}S(\bm{q})=1$, and
\begin{gather}
S_{\mathrm{AFM}}
=\sum_{\lvert q_x-\pi\rvert,\lvert q_y-\pi\rvert\le\pi/4}S(\bm{q}).
\label{eq:Safm}
\end{gather}
By the sum rule, $S_{\mathrm{AFM}}>1/2$ implies $S(\bm{0})<1/2$.
Error bars on $P$ denote one binomial standard deviation.

\subsection{Quantum-light ensemble and exact comparison}
\label{sec:meth_ql}

In the prescribed-field ensemble, a single-mode squeezed vacuum is sampled by
\begin{gather}
E_{\mathrm{s}}=A_0 z,\quad E_{\mathrm{c}}=0,
\label{eq:SV}
\end{gather}
with standard normal $z$ (chi-squared intensity distribution with one degree of freedom, $\langle I\rangle\propto A_0^2$).
For squeezed and displaced squeezed light [Eq.~\eqref{eq:f}], we retain the antisqueezed quadrature and neglect fluctuations in the orthogonal squeezed quadrature, whose variance is smaller by $\mathrm{e}^{-4r}$; this remains valid even at small $f$ provided $f n_{\mathrm{ph}}=\sinh^2 r\gg 1$ for mean photon number $n_{\mathrm{ph}}=\lvert\beta\rvert^2+\sinh^2 r$.
By contrast, thermal light has equal variances in both quadratures and is sampled with two independent standard normal variables $z_1$ and $z_2$,
\begin{gather}
E_{\mathrm{s}}=\frac{A_0}{\sqrt{2}}\,z_1,\quad E_{\mathrm{c}}=\frac{A_0}{\sqrt{2}}\,z_2,
\label{eq:th}
\end{gather}
giving an exponential intensity distribution.
For $M$ independent, equally populated squeezed-vacuum modes, the total intensity follows a Gamma distribution of shape $M/2$ \cite{Heimerl2024, Lyu2026}, coinciding with thermal light at $M=2$.
On $L=8$, $P_{\mathrm{cw}}(A)$ uses $32$--$128$ trajectories per amplitude (keeping the bootstrap uncertainty of Eq.~\eqref{eq:conv} below $0.002$), while direct real-time simulations use $400$ trajectories along the displaced cuts and $200$ ($64$ for coherent light) at $A_0=1$ and $2$.

To compare this prescribed-field approximation with exact electron--photon dynamics (Extended Data Fig.~\ref{fig:ql}), we consider an open eight-site chain of four spinless fermions without localized spins,
\begin{align}
H_{\mathrm{el}}(A)&=-t_{\mathrm{h}}\sum_{j=1}^{7}
\bigl(\mathrm{e}^{\mathrm{i}A}c_{j+1}^{\dagger}c_j+\mathrm{H.c.}\bigr)\notag\\
&\quad +V_1\sum_{j=1}^{7}n_j n_{j+1}
+V_2\sum_{j=1}^{6}n_j n_{j+2},
\label{eq:Hel}
\end{align}
with $t_{\mathrm{h}}=1$, $V_1=1$, and $V_2=0.5$, coupled to a quantized mode ($\omega_0=1$) via $A=g(\hat{a}+\hat{a}^{\dagger})$ in $H=H_{\mathrm{el}}(A)+\omega_0\hat{a}^{\dagger}\hat{a}$.
The coupling is fixed by the classical amplitude $A_{\mathrm{v}}=2g\sqrt{\langle\hat{a}^{\dagger}\hat{a}\rangle}=1$, so $g$ decreases as the photon number grows; evolution runs to $t=60$ with $\Delta t=0.02$.
For each instantaneous kinetic-energy eigenlevel $\nu$, let $n_{\nu}$ be its occupation averaged over $50\le t\le 60$.
Extended Data Fig.~\ref{fig:ql}a shows their occupation spread defined by the standard deviation over the eight levels, $[\frac{1}{8}\sum_{\nu=1}^{8}(n_{\nu}-\bar{n})^{2}]^{1/2}$, where $\bar{n}=\frac{1}{8}\sum_{\nu=1}^{8}n_{\nu}$.
The maximum deviation $\max_{\nu}\lvert n_{\nu}^{\mathrm{pres}}-n_{\nu}^{\mathrm{ex}}\rvert$ between the prescribed-field ensemble and the exact evolution decreases steadily with mean photon number and reaches the $10^{-3}$ level by $4096$ photons ($7\times 10^{-4}$ for squeezed vacuum, within the Monte Carlo standard error for $12000$ samples, and $5\times 10^{-4}$ for a coherent state; Extended Data Fig.~\ref{fig:ql}b).

The prescribed-field ensemble draws $\beta_0=(q+\mathrm{i}p)/2$ from the Wigner function [$\mathrm{Var}(q)=\mathrm{e}^{-2r}$, $\mathrm{Var}(p)=\mathrm{e}^{2r}$ for squeezed vacuum with $r=\mathrm{arcsinh}\sqrt{\langle\hat{a}^{\dagger}\hat{a}\rangle}$] and drives the electrons with $\beta(t)=\beta_0\mathrm{e}^{-\mathrm{i}\omega_0 t}$.
The oscillator-Wigner ensemble adds electronic backaction,
\begin{gather}
\mathrm{i}\dot{\beta}=\omega_0\beta
+g\bigl\langle\partial H_{\mathrm{el}}/\partial A\bigr\rangle.
\label{eq:osc}
\end{gather}
Ensembles use $12000$ samples up to $4096$ photons and $6000$ samples at higher photon numbers, and the exact Fock space is truncated well past the initial photon-number tail (below $10^{-6}$ for squeezed vacuum and $10^{-8}$ for coherent light, with an additional Fock-state margin).

\subsection{Robustness of the fixed-amplitude threshold}
\label{sec:meth_robust}

The continuous-wave step remains at $A\approx 1.46$ across $L=8$--$24$ with size-independent transition onset (Extended Data Fig.~\ref{fig:scale}a).
On $L=12$ and $20$, the momentum mesh restricts Eq.~\eqref{eq:Safm} to $\pm\pi/6$ and $\pm\pi/5$.
Subsequent ordering into a single domain depends on system size (Extended Data Fig.~\ref{fig:size}a).
At $A=1.8$, $\langle S_{\mathrm{AFM}}\rangle$ saturates near unity across $L=8$--$16$ by $t\approx 200$, whereas $\langle S(\pi,\pi)\rangle$ grows more slowly with increasing $L$ and is still rising at $t=300$ on $L=16$, indicating coarsening N\'eel domains or a long-wavelength twist of the N\'eel vector; the $(\pi,\pi)$ pattern corresponds to G-type antiferromagnetism on the cubic lattice \cite{Hamano2025}.

Since switching slows near threshold, extending the observation window lowers $A_{\mathrm{c}}$ (Extended Data Fig.~\ref{fig:size}b).
In runs to $\tau_{\mathrm{obs}}=3600$ on $L=8$, trajectories at $A\le 1.26$ relax back toward the ferromagnet whereas all trajectories at $A\ge 1.30$ switch, bracketing
\begin{gather}
1.26 < A_{\mathrm{c}}(3600) \le 1.30,
\label{eq:Ac}
\end{gather}
about $23\%$ lower in intensity than $A_{\mathrm{c}}(300)$.
At $\tau_{\mathrm{obs}}=600$, squeezed-vacuum and thermal ensembles continue to follow Eq.~\eqref{eq:P} using $I_{\mathrm{c}}(600)$ (Extended Data Fig.~\ref{fig:size}c).

Over $\delta\theta=0.02$--$0.4\,\mathrm{rad}$ at $A=1.46$ and $1.55$, the median time $\tau_{\mathrm{sw}}$ to lose ferromagnetic order grows approximately logarithmically as $\tau_{\mathrm{sw}}\approx\tau_0+\gamma^{-1}\ln(1/\delta\theta)$ (Extended Data Fig.~\ref{fig:scale}c).
Smaller spin damping slows switching while keeping the transition sharp (Extended Data Fig.~\ref{fig:scale}b); at $\alpha=0.2$ and $\tau_{\mathrm{obs}}=600$, both ferromagnetic loss and N\'eel order still rise sharply from zero to one over a narrow amplitude window.
Scanning the drive frequency over $\omega=0.5$--$2$ on $L=8$ keeps the step fixed at vector-potential amplitude $A_{\mathrm{c}}/\omega\approx 1.46$ ($I_{\mathrm{c}}\propto\omega^2$), though at $\omega=2$ stronger interband excitation partially suppresses saturation above threshold.

\subsection{Temporal correlations and envelope dependence}
\label{sec:meth_coh}

The coherence map in Fig.~\ref{fig:coh}a samples $29$ mean intensities ($x=0.5$--$4$) across $11$ coherence times ($\tau_{\mathrm{c}}=5\times 2^{k/2}$, $k=0,\ldots,10$) with $416$ trajectories per cell, yielding $612$--$957$ shots per point in Fig.~\ref{fig:coh}c.
Resolving the Gaussian-correlated ensemble at $x=2$ by the longest continuous dwell interval $t_{>}$ above $A_{\mathrm{c}}=1.46$ confirms that switching is controlled by $t_{>}$ relative to $\tau_{\mathrm{sw}}$ in the narrowband regime ($\tau_{\mathrm{c}}=40, 160$), whereas at $\tau_{\mathrm{c}}=10$ substantial switching occurs even for excursions much shorter than $\tau_{\mathrm{sw}}$ (Extended Data Fig.~\ref{fig:ou}).

For a single-mode squeezed vacuum stabilized by a Markovian reservoir of damping rate $\kappa$, the classical Wigner ensemble carries an Ornstein--Uhlenbeck (OU) envelope $\langle X(t)X(t')\rangle=A_0^2\mathrm{e}^{-\lvert t-t'\rvert/\tau_{\mathrm{c}}}$ with $\tau_{\mathrm{c}}=2/\kappa$ \cite{Ono2026}.
Because continuous-time OU paths are nondifferentiable, the derivative term $-\dot{X}(t)/\omega$ in $\bm{E}(t)=-\mathrm{d}\bm{A}/\mathrm{d}t$ has a variance that diverges as $\Delta t\to 0$.
Passing an OU process $Y(t)$ of correlation time $\tau_{\mathrm{c}}$ through a low-pass filter, $\tau_{\mathrm{cut}}\dot{X}=Y-X$ (rescaled to $\langle X^2\rangle=A_0^2$), restores a finite electric-field bandwidth with $\langle\dot{X}^2\rangle=A_0^2/(\tau_{\mathrm{c}}\tau_{\mathrm{cut}})$ and integral correlation time $\tau_{\mathrm{c}}+\tau_{\mathrm{cut}}$.
With $\tau_{\mathrm{cut}}=2$, the envelope-derivative contribution to the mean-square electric field stays small (at most $10\%$ down to $\tau_{\mathrm{c}}=5$, comparable to $6.3\%$ for the Gaussian-correlated envelope), and the filtered OU drive reproduces both subthreshold suppression and above-threshold enhancement down to the shortest coherence times computed, closely matching the Gaussian-correlated results.
The unfiltered OU drive agrees for $\tau_{\mathrm{c}}\gtrsim 20$, but its switching probability drops artificially above threshold at shorter coherence times ($\tau_{\mathrm{c}}\le 10$) because of the divergent envelope derivative.

Evaluating the carrier-phase-averaged effective electric-field intensity at unit time intervals,
\begin{gather}
E_{\mathrm{eff}}^{2}
=\frac{\int_{0}^{\tau_{\mathrm{obs}}}
\bigl[(\eta X)^{2}+\bigl(\partial_{t}(\eta X)/\omega\bigr)^{2}\bigr]\,\mathrm{d}t}
{\int_{0}^{\tau_{\mathrm{obs}}}\eta^{2}\,\mathrm{d}t},
\end{gather}
makes the dynamical suppression in Fig.~\ref{fig:coh}c even sharper.
Within $E_{\mathrm{eff}}\in[1.60,1.75)$, $P$ drops from $0.89$ at $\tau_{\mathrm{c}}=160$ to $0.10$ at $\tau_{\mathrm{c}}=5$ (compared with $0.89$ to $0.16$ for $A_{\mathrm{eff}}$), and shots in $E_{\mathrm{eff}}\in[1.75,1.90)$ at $\tau_{\mathrm{c}}=5$ still switch far less often ($P=0.32$) than shots in $[1.46,1.60)$ at $\tau_{\mathrm{c}}=160$ ($P=0.71$).

\subsection{Electronic relaxation and finite-pulse dynamics}
\label{sec:meth_relax}

The driven and thermal states differ in both structure factor and single-particle density of states.
Whereas the ferromagnet has two wide bands meeting at $\varepsilon=0$ and the thermal paramagnet retains two broadened Hund humps, the driven antiferromagnet narrows the bands around $\pm J_{\mathrm{H}}$.
Since local minority-spin occupation is similar across the driven, thermal, and uniformly occupied states, the states are distinguished by their energy-resolved occupation.
In Fig.~\ref{fig:nonthermal}a (inset), lower-band instantaneous eigenstates of $H(\bm{A}(t))$ from $16$ trajectories at $A=1.5$ sampled over $255\le t\le 400$ ($\Delta t_{\mathrm{meas}}=5$, $30$ snapshots per trajectory) are sorted by energy into $10$ equal-count bins ($3072$ eigenstates per bin); the driven occupation stays within $0.489$--$0.501$ across all bins with upper-band occupation $0.00779\pm 0.00033$ per site, whereas the Fermi--Dirac distribution at $T=2.3$ on the same spin backgrounds falls from $0.610$ to $0.378$.
Full electron--spin equilibration via a Langevin field in Eq.~\eqref{eq:LLG} at $T=2.3$ ($\approx 8\times 10^{3}\,\mathrm{K}$ for $t_{\mathrm{h}}=0.3\,\mathrm{eV}$, matching the stored electronic energy) or at $T=6.1$ (matching total drive work including Gilbert dissipation) produces a featureless paramagnet with $S(\bm{q})\approx 1/N$ and no switching trajectories.
Fermi--Dirac electrons on the cold spin bath without light preserve ferromagnetism.

Without electronic relaxation at $\alpha=1$, N\'eel order develops during sufficiently long pulses (requiring flat tops above $\tau_{\mathrm{on}}=40$ at $A=2$, and a minimum flat-top duration between $20$ and $40$ at $A=2.5$) but decays rapidly once the drive turns off.
To include electronic thermalization and lattice cooling, we supplement Eq.~\eqref{eq:vN}, still coupled to Eq.~\eqref{eq:LLG}, by
\begin{align}
\frac{\mathrm{d}\rho}{\mathrm{d}t}
&=-\mathrm{i}\bigl[H(t),\rho\bigr]
-\frac{\rho-\rho_{\mathrm{eq}}(t;T_{\mathrm{eff}})}{\tau_{\mathrm{rel}}}
-\frac{\rho-\rho_{\mathrm{eq}}(t;T_{\mathrm{bath}})}{\tau_{\mathrm{bath}}},
\label{eq:rho}
\end{align}
where $\rho_{\mathrm{eq}}(t;T)$ is the instantaneous-eigenbasis Fermi--Dirac distribution at temperature $T$ conserving $N_{\mathrm{e}}$, updated every $0.1\ll\tau_{\mathrm{rel}}$.
Here, $T_{\mathrm{eff}}$ satisfies the energy-conserving condition $\Tr[H\rho_{\mathrm{eq}}(t;T_{\mathrm{eff}})]=\Tr(H\rho)$, and the second channel cools the electrons toward a cold lattice bath at $T_{\mathrm{bath}}=0.05$ on the timescale $\tau_{\mathrm{bath}}$ (omitted as $\tau_{\mathrm{bath}}\to\infty$ when isolating energy-conserving thermalization, while single-channel cold-bath cooling replaces $T_{\mathrm{eff}}$ by $T_{\mathrm{el}}=0.05$ with $\tau_{\mathrm{bath}}\to\infty$).
In the limit $\tau_{\mathrm{rel}},\tau_{\mathrm{bath}}\to\infty$, Eq.~\eqref{eq:rho} recovers Eq.~\eqref{eq:vN}.
Equations~\eqref{eq:LLG} and \eqref{eq:rho} give the total-spin balance
\begin{gather}
\frac{\mathrm{d}\bm{S}_{\mathrm{tot}}}{\mathrm{d}t}
=-\alpha\sum_i\bm{S}_i\times\frac{\mathrm{d}\bm{S}_i}{\mathrm{d}t}
+\frac{1}{2}\sum_i\Tr\bigl(\bm{\sigma}_i\,\dot{\rho}_{\mathrm{rel}}\bigr),
\label{eq:spinbud}
\end{gather}
with $\dot{\rho}_{\mathrm{rel}}=-[\rho-\rho_{\mathrm{eq}}(t;T_{\mathrm{eff}})]/\tau_{\mathrm{rel}}-[\rho-\rho_{\mathrm{eq}}(t;T_{\mathrm{bath}})]/\tau_{\mathrm{bath}}$, and the drive-work balance
\begin{align}
W_{\mathrm{drive}}(t)&=\bigl[E(t)-E(0)\bigr]\notag\\
&\quad +\int_0^{t}\bigl[Q_{\mathrm{G}}(t')-\Tr\bigl(H(t')\,\dot{\rho}_{\mathrm{rel}}(t')\bigr)\bigr]\,\mathrm{d}t',
\label{eq:W}
\end{align}
where $E(t)=\langle H(t)\rangle$ and $Q_{\mathrm{G}}=\bigl[\alpha/(1+\alpha^2)\bigr]\sum_i\lvert\bm{S}_i\times\bm{h}_i\rvert^2$.

In $\mathrm{La}_{0.7}\mathrm{Ca}_{0.3}\mathrm{MnO}_3$ pumped at $1.6\,\mathrm{eV}$, carrier thermalization takes $\approx 78\,\mathrm{fs}$ ($\sim 36\,\hbar/t_{\mathrm{h}}$ for $t_{\mathrm{h}}=0.3\,\mathrm{eV}$), electron--lattice energy transfer $2.6\,\mathrm{ps}$ ($\approx 1187\,\hbar/t_{\mathrm{h}}$), and lattice--spin equilibration $31.5\,\mathrm{ps}$ \cite{Bielecki2010}.
For the $A=2.5$ pulse ($\tau_{\mathrm{on}}=60$, drive off at $t=80$) on $L=8$ at $\alpha=1$, N\'eel order develops during illumination under both energy-conserving thermalization ($\tau_{\mathrm{rel}}=32$) and cold-bath cooling ($\tau_{\mathrm{rel}}=10$), as the drive holds the lower-band occupation nearly uniform while on.
After turn-off, cold-bath cooling rapidly restores the Fermi step and erases N\'eel order, whereas energy-conserving thermalization sustains and strengthens it; likewise, states prepared without electronic relaxation at $\alpha=1$ and evolved field-free at $\alpha=0.05$ ($n=4$ trajectories each) decay within a fraction of a picosecond under Gilbert damping alone or cold-bath cooling ($\tau_{\mathrm{rel}}=10$), while energy-conserving thermalization ($\tau_{\mathrm{rel}}=20$) sustains $\langle S_{\mathrm{AFM}}\rangle\approx 0.75$ through $t=450$ because the narrow N\'eel lower band keeps the hot thermalized occupation nearly uniform, whereas a ferromagnet at the same electronic temperature without light remains ferromagnetic.
At $\alpha=0.05$, N\'eel order fails to form during the pulse under any electronic relaxation channel, including slow lattice cooling.
By Eq.~\eqref{eq:spinbud}, during the $\alpha=1$ switch $97\%$ of the total spin change is carried by the Gilbert torque, whereas at $\alpha=0.05$ electronic heating depolarizes itinerant spins while Gilbert spin outflow remains negligible.

For the finite-pulse ensembles in Fig.~\ref{fig:nonthermal}b,c ($L=8$, $\alpha=1$, $\tau_{\mathrm{on}}=60$, drive off at $t=80$, $\tau_{\mathrm{rel}}=32$, $\tau_{\mathrm{bath}}=1187$, $T_{\mathrm{bath}}=0.05$, evolved to $t=600$ with $\Delta t_{\mathrm{meas}}=5$), we determine the fixed-amplitude threshold from a scan over nine amplitudes in $A\in[1.35,1.85]$ ($24$ trajectories per amplitude).
At the readout time $t=160$, switching rises sharply across a single grid interval from zero at $A\le 1.60$ to $21/24$ at $A=1.65$ and unity for $A\ge 1.70$; linear interpolation gives $A_{\mathrm{c}}^{\mathrm{pulse}}(160)\approx 1.63$, compared with $1.69$ at pulse end.
We linearly interpolate the measured switching fractions and extend the response as zero and unity below and above the sampled amplitude range, respectively; convolving this curve with the quadrature distribution Eq.~\eqref{eq:f} at $A_0=1.556$ ($x_{\mathrm{eff}}\approx 0.91$) agrees with all four direct ensembles within binomial uncertainty (exact binomial $p\ge 0.16$).
Across all $352$ trajectories, every shot already in the N\'eel state at $t=80$ ($64$ in total) remains above $S_{\mathrm{AFM}}=1/2$ at every sampled time through $t=200$, and the ordering $P_{\mathrm{AFM}}(f{=}0.1)>P_{\mathrm{AFM}}(f{=}0.02)\approx P_{\mathrm{AFM}}(f{=}1)\gg P_{\mathrm{AFM}}(f{=}0)$ at $t=160$ persists when the classification cut is varied between $S_{\mathrm{AFM}}>0.4$ and $0.6$.

Finite lattice cooling also separates the post-pulse readout window from the subsequent magnetic relaxation, keeping the ensemble contrast $P_{\mathrm{AFM}}(f{=}0.1)-P_{\mathrm{AFM}}(f{=}0)$ above $0.3$ through $t=320$ before it fades by $t=400$ and vanishes by $t=600$.
By $t=600$, none of the $352$ trajectories satisfies the N\'eel criterion ($S_{\mathrm{AFM}}>1/2$), while the fraction satisfying the ferromagnetic criterion ($S(\bm{0})>1/2$) increases in all four ensembles between $t=160$ and $600$, reaching $51$--$69\%$.
In paired runs without lattice cooling ($\tau_{\mathrm{bath}}\to\infty$, identical seeds and quadrature draws), coherent trajectories slowly drift into the N\'eel state after the pulse, reaching $11/64$ at $t=400$ compared with $0/64$ at $\tau_{\mathrm{bath}}=1187$, showing that delayed subthreshold switching is suppressed once electron--lattice cooling is present.

\subsection{Experimental scales and absorption}
\label{sec:meth_lab}

We adopt the representative scales $t_{\mathrm{h}}=0.3\,\mathrm{eV}$ and $a=0.4\,\mathrm{nm}$ for perovskite manganites such as $\mathrm{La}_{1-\delta}\mathrm{Sr}_{\delta}\mathrm{MnO}_3$ near $\delta=0.3$ \cite{Urushibara1995} and $\mathrm{Nd}_{0.5}\mathrm{Sr}_{0.5}\mathrm{MnO}_3$ \cite{Kuwahara1995, Shimomura1999}.
The model units are $t_{\mathrm{h}}/(ea)=7.5\,\mathrm{MV/cm}$ and $\hbar/t_{\mathrm{h}}=2.19\,\mathrm{fs}$.
At $A=1.30$, the upper end of the bracket $1.26<A_{\mathrm{c}}(3600)\le 1.30$, $\lvert\bm{E}\rvert=13.8\,\mathrm{MV/cm}$ and $I_{\mathrm{c}}(3600)\approx 2.5\times 10^{11}\,\mathrm{W/cm}^{2}$; the lower end lies at $2.4\times 10^{11}\,\mathrm{W/cm}^{2}$.
Both lie near $\lambda\approx 4.1\,\upmu\mathrm{m}$.
The $\tau_{\mathrm{obs}}=300$ ($0.66\,\mathrm{ps}$) threshold is higher, $\approx 3.2\times 10^{11}\,\mathrm{W/cm}^{2}$.
Since $A_{\mathrm{c}}/\omega\approx 1.46$ holds down to $\omega=0.5$, halving $\omega$ lowers this $\tau_{\mathrm{obs}}=300$ intensity fourfold, to $\approx 8\times 10^{10}\,\mathrm{W/cm}^{2}$ at $\lambda\approx 8.3\,\upmu\mathrm{m}$.
These values are vacuum-equivalent intensities corresponding to the internal electric field (with in-medium energy flux $n_{\mathrm{r}}I_{\mathrm{c}}$); the required incident intensity is higher because of surface reflection.
Phase-locked multi-terahertz transients tunable from $10$ to $72\,\mathrm{THz}$ reach peak fields of $108\,\mathrm{MV/cm}$ \cite{Sell2008}, $25\,\mathrm{fs}$ single-mode BSV at $1.6\,\upmu\mathrm{m}$ reaches $2\,\mathrm{TW/cm}^{2}$ \cite{Rasputnyi2024}, and mode-tunable BSV at $2.06\,\upmu\mathrm{m}$ reaches $\sim 10\,\upmu\mathrm{J}$ ($>10^{14}$ photons) \cite{Lyu2026}.

Linear attenuation $\mathrm{e}^{-z/\ell_{\mathrm{lin}}}$, with $\ell_{\mathrm{lin}} = n_{\mathrm{r}} c \epsilon_0 / \sigma_1$, is intensity independent and preserves the shape of $p(I)$.
For mid-infrared refractive index $n_{\mathrm{r}}=2$--$3$ and conductivity $\sigma_1$ of several hundred to a few thousand $\Omega^{-1}\mathrm{cm}^{-1}$ \cite{Okimoto1997opt}, $\ell_{\mathrm{lin}}\approx 0.02$--$0.3\,\upmu\mathrm{m}$, whereas the driven-state dissipation depth $\ell_{\mathrm{work}}=n_{\mathrm{r}}I/(a^{-3}\,\mathrm{d}w/\mathrm{d}t)$ (using $w=W_{\mathrm{drive}}/L^2$ from Eq.~\eqref{eq:W}, without electronic relaxation) is several micrometers, far longer than $\ell_{\mathrm{lin}}$.
For films much thinner than $\ell_{\mathrm{lin}}$, the internal intensity is approximately uniform and linear attenuation preserves the shape of the intensity distribution.

At $A=1.5$ and $t=300$, the model absorbs $0.51\,\mathrm{eV}$ per Mn ($0.20\,\mathrm{eV}$ retained by electrons), corresponding to a few hundred kelvin for a heat capacity of $15\,k_{\mathrm{B}}$ per formula unit \cite{Khlopkin2000}.
Extrapolating the equilibrium weak-field conductivity of metallic manganites into the strong-field regime gives a larger reference value.
At threshold over $\tau_{\mathrm{obs}}=300$ (vacuum-equivalent fluence $I_{\mathrm{c}}(300)\tau_{\mathrm{obs}}\approx 0.21\,\mathrm{J/cm}^{2}$), the linear Joule dissipation $\frac{1}{2}\sigma_1\lvert\bm{E}\rvert^2\tau_{\mathrm{obs}}a^3 = n_{\mathrm{r}}[I_{\mathrm{c}}(300)\tau_{\mathrm{obs}}/\ell_{\mathrm{lin}}]a^3$ is roughly $10$--$100\,\mathrm{eV}$ per Mn for $\sigma_1$ of several hundred to a few thousand $\Omega^{-1}\mathrm{cm}^{-1}$, without accounting for strong-field saturation or changes in $\sigma_1$ during switching.
However, linear absorption is not required for the switching mechanism; in a clean and fully polarized double-exchange ferromagnet, the regular finite-frequency conductivity vanishes [$\sigma_1^{\mathrm{reg}}(\omega>0)=0$], while Peierls-phase driving still triggers the magnetic instability from small spin fluctuations.
Since the threshold electric-field amplitude scales linearly with $\omega$ at fixed $A_{\mathrm{c}}/\omega$, linear dissipation scales as $\omega^2\sigma_1(\omega)$, and keeping it below the $\approx 0.5\,\mathrm{eV}$ per Mn model drive work corresponds to $\sigma_1\lesssim 16\,\Omega^{-1}\mathrm{cm}^{-1}$ at $\lambda\approx 4.1\,\upmu\mathrm{m}$ (or $\lesssim 64\,\Omega^{-1}\mathrm{cm}^{-1}$ at $\lambda\approx 8.3\,\upmu\mathrm{m}$).
Compared with coherent excitation at threshold, subthreshold BSV reduces the mean incident fluence and associated linear heating while retaining a finite switching probability through its high-intensity tail [Eq.~\eqref{eq:P}].
Experimental observation therefore favors materials with a low-loss spectral window away from Drude, incoherent, and interband absorption, together with sufficient effective spin damping.

\subsection{Use of artificial intelligence (AI)}
Large language models (Gemini 4 Neon, Grok 4.7, GPT-6.2 Sol, and GPT-6.3 Astra) were used to assist with checking theoretical calculations, implementing and validating computational code, and refining the writing.
The authors supervised all AI-assisted tasks, critically reviewed all outputs, and independently verified the theoretical calculations and computational results.

\section{Data availability}
The data used to produce the plots in this work are available from the corresponding author upon request.

\section{Code availability}
The codes are available from the corresponding author upon request.

\section{Acknowledgements}
This work was supported by the Japan Society for the Promotion of Science (JSPS) KAKENHI Grants No.\ JP23K13052, No.\ JP24K00563, No.\ JP26K06993, No.\ JP26K00646, No.\ JP25K17343, and No.\ JP26K21749.
The numerical calculations were performed using the facilities of the Supercomputer Center, the Institute for Solid State Physics, the University of Tokyo.

\section{Author contributions}
A.O. conceived the study, carried out the theory and numerical calculations, and wrote the manuscript. A.O. and S.I. discussed the results.

\section{Competing interests}
The authors declare no competing interests.

%\clearpage
\onecolumngrid
\section{Extended data}
\setcounter{figure}{0}
\setcounter{table}{0}
\renewcommand{\figurename}{Extended Data Fig.}
\renewcommand{\tablename}{Extended Data Table}
\renewcommand{\thetable}{\arabic{table}}
\renewcommand{\theHfigure}{ED\arabic{figure}}
\renewcommand{\theHtable}{ED\arabic{table}}

\begin{figure*}[h]\centering
\includegraphics[width=\textwidth]{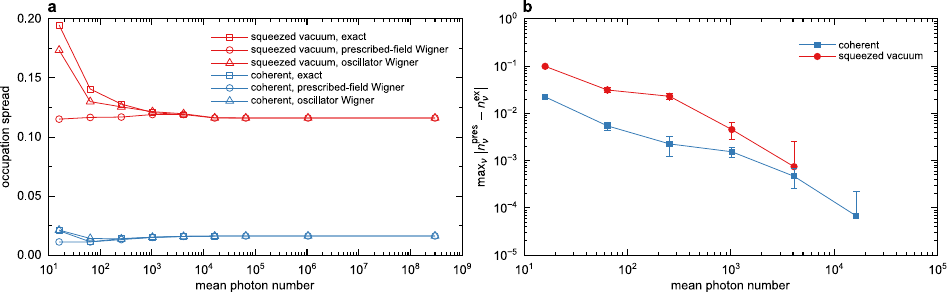}
\captionof{figure}{Comparison of the prescribed-field ensemble with exact dynamics for the chain in Eq.~\eqref{eq:Hel}, at fixed classical amplitude $A_{\mathrm{v}}=1$.
\textbf{a},~Occupation spread, the standard deviation over the eight instantaneous kinetic-energy levels of their occupations averaged from $t=50$ to $t=60$, for coherent and squeezed-vacuum states under exact, prescribed-field Wigner, and oscillator-Wigner [Eq.~\eqref{eq:osc}] evolution.
\textbf{b},~Maximum, over these levels, of $\lvert n_{\nu}^{\mathrm{pres}}-n_{\nu}^{\mathrm{ex}}\rvert$ for the same time-averaged occupations.
Error bars show the maximum Monte Carlo s.e.m. across levels (upper bar only where the lower bound falls below zero).}
\label{fig:ql}
\end{figure*}

\begin{figure*}[h]\centering
\includegraphics[width=\textwidth]{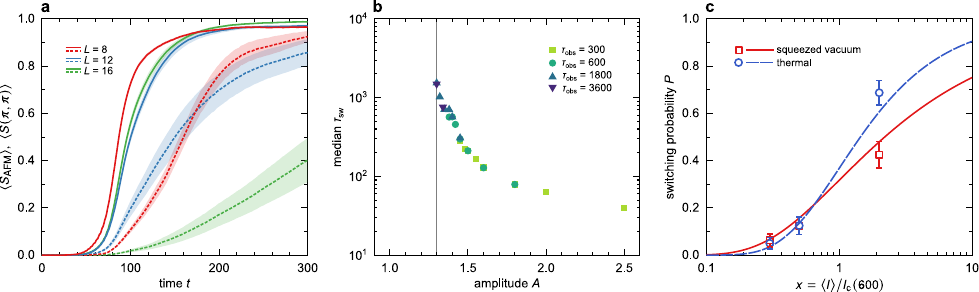}
\captionof{figure}{Growth of N\'eel correlations and observation-window scaling of the continuous-wave transition at $\omega=1$.
\textbf{a},~Time evolution of ensemble-mean $\langle S_{\mathrm{AFM}}\rangle$ (solid curves) and $\langle S(\pi,\pi)\rangle$ (dashed curves) at fixed amplitude $A=1.8$ and $\alpha=1$ on $L=8$ ($n=32$), $12$ ($n=16$), and $16$ ($n=8$); shading denotes $\pm 1\,\mathrm{s.e.m.}$
The window-integrated weight saturates near unity for all three sizes, whereas the development of global N\'eel order is substantially delayed on $L=16$.
\textbf{b},~Median switching time $\tau_{\mathrm{sw}}$ on $L=8$ for observation windows $\tau_{\mathrm{obs}}=300$, $600$, and $1800$, together with the $\tau_{\mathrm{obs}}=3600$ runs ($n=16$) at $A=1.30$ and $1.34$.
The vertical line marks the upper edge of Eq.~\eqref{eq:Ac}.
\textbf{c},~Switching probability at $\tau_{\mathrm{obs}}=600$ on $L=8$ for squeezed-vacuum and thermal ensembles, compared with Eq.~\eqref{eq:P} at $I_{\mathrm{c}}(600)$.}
\label{fig:size}
\end{figure*}

\begin{figure*}[h]\centering
\includegraphics[width=\textwidth]{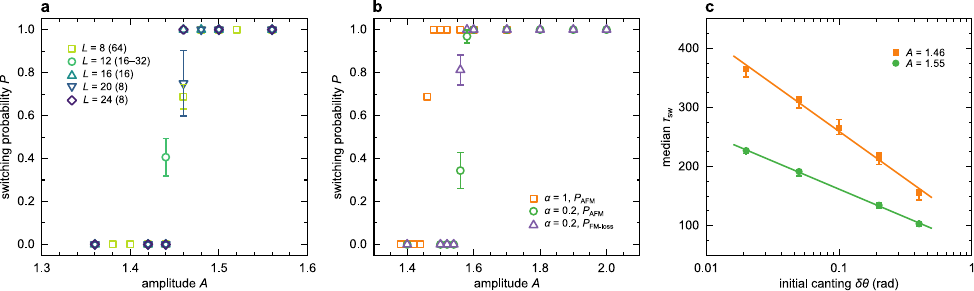}
\captionof{figure}{System-size, damping, and initial-canting dependence of the continuous-wave threshold at $\omega=1$ with closed-shell boundaries.
\textbf{a},~N\'eel switching probability $P$ at $\tau_{\mathrm{obs}}=300$ and $\alpha=1$ for $L=8$--$24$ (trajectory counts in parentheses).
\textbf{b},~Fixed-amplitude probabilities of N\'eel ordering ($P_{\mathrm{AFM}}$, $S_{\mathrm{AFM}}>1/2$) and ferromagnetic loss ($P_{\mathrm{FM\text{-}loss}}$, $S(\bm{0})<1/2$) at smaller damping $\alpha=0.2$ on $L=8$ at $\tau_{\mathrm{obs}}=600$ ($n=32$), compared with $\alpha=1$ at $\tau_{\mathrm{obs}}=300$.
\textbf{c},~Median switching time $\tau_{\mathrm{sw}}$ versus initial canting $\delta\theta$ on $L=8$ at $A=1.46$ and $1.55$ [error bars span the interquartile range; lines are fits to $\tau_0+\gamma^{-1}\ln(1/\delta\theta)$].}
\label{fig:scale}
\end{figure*}

\begin{figure*}[h]\centering
\includegraphics[scale=1]{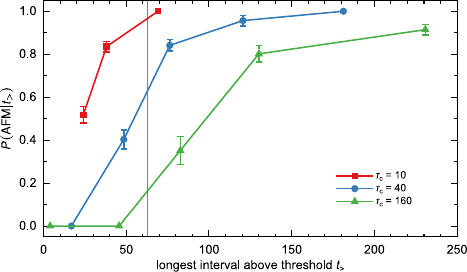}
\captionof{figure}{Switching probability for the Gaussian-correlated drive at $x=2$ ($A_0=2.065$, $416$ trajectories for each $\tau_{\mathrm{c}}$) conditioned on the longest continuous interval $t_{>}$ above $A_{\mathrm{c}}=1.46$.
For the narrowband drives at $\tau_{\mathrm{c}}=40$ and $160$, switching rises sharply once $t_{>}$ approaches and exceeds $\tau_{\mathrm{sw}}$; at $\tau_{\mathrm{c}}=10$ (spectral half width $\Delta\omega/\omega=\sqrt{\pi\ln 2}/(\omega\tau_{\mathrm{c}})$), substantial switching occurs even for much shorter dwell intervals.
The vertical line marks $\tau_{\mathrm{sw}}(A{=}2)=62.5$.}
\label{fig:ou}
\end{figure*}

\clearpage
\twocolumngrid
\bibliography{reference,reference_unpublished}

\end{document}